\let\KernelLabel\label
\documentclass[
10pt,
amsmath,
amssymb,
aps,
prd,
preprintnumbers,
superscriptaddress,
eqsecnum,
showpacs,
nofootinbib,
showkeys,
twocolumn,
floatfix,
longbibliography
]{revtex4-2}
\IfFormatAtLeastTF{2023-06-01}{%
  \let\label\KernelLabel
  \expandafter\let\csname ltx@label\endcsname\label
}{}
\usepackage[dvipsnames]{xcolor}
\newcommand{\BCrev}[1]{#1}
\usepackage{graphicx,mathtools,mathrsfs,physics,slashed}
\usepackage{etoolbox,ragged2e}
\usepackage{hyperref,orcidlink}
\hypersetup{hidelinks}
\makeatletter
\patchcmd{\@bibdataout@aps}{author="08"}{author="48"}{}{}
\long\def\@makecaption#1#2{%
  \par\vskip\abovecaptionskip
  \begingroup\small\rmfamily\raggedright
    \@make@capt@title{#1}{#2}\par
  \endgroup\vskip\belowcaptionskip
}
\makeatother

\providecommand{\eps}{\epsilon}

\providecommand{\rbounce}{r_*^{\mathrm{bounce}}}

\begin{document}
\renewcommand{\bibpreamble}{\RaggedRight}

\title{
Prompt Response of Kerr Black Holes\texorpdfstring{\\}{ }%
from Branch Cuts of the Retarded Green's Function
}


\author{Yusuke Manita\orcidlink{0000-0002-2673-8404}}
\affiliation{Perimeter Institute for Theoretical Physics, Waterloo, Ontario, N2L 2Y5, Canada}
\affiliation{Department of Physics, Tokyo Metropolitan University, 1-1 Minami-Osawa, Hachioji, Tokyo 192-0397, Japan}
\author{Kei-ichiro Kubota\orcidlink{0000-0002-1576-4332}}
\affiliation{Institute for Cosmic Ray Research, The University of Tokyo, 5-1-5 Kashiwanoha, Kashiwa, Chiba 277-8582, Japan}
\affiliation{Department of Physics, Tokyo Metropolitan University, 1-1 Minami-Osawa, Hachioji, Tokyo 192-0397, Japan}
\author{Hayato Motohashi\orcidlink{0000-0002-4330-7024}}
\affiliation{Department of Physics, Tokyo Metropolitan University, 1-1 Minami-Osawa, Hachioji, Tokyo 192-0397, Japan}

\date{\today}

\begin{abstract}
We reconstruct the prompt gravitational response of a Kerr black hole to a source localized in radius and angle.
We adopt a contour-closing prescription based on the oblate radial phases.
At future null infinity, the prompt part of the retarded Green's function then reduces to a branch-cut integral along the positive imaginary axis and a small-circle integral around $\omega=0$.
We evaluate both integrals using the Mano--Suzuki--Takasugi formalism, including frequency-dependent angular mode mixing.
For four black hole spins, we compare the complex spherical modes $\ell=2,3,4$ at $m=2$ with time-domain solutions of the Teukolsky equation.
Without fitting amplitudes or time shifts, we capture how the source radius affects the timing of waveform minima and how the source colatitude affects relative mode amplitudes.
Relative $L^2$ errors are typically below $1\%$ in time bins away from the endpoints of the comparison interval.
At the resolutions used here, the errors are larger near direct arrival and grow sharply near the oblate threshold.
\end{abstract}

\maketitle

\section{\label{sec:intro}Introduction}
Gravitational waves provide direct access to the strong-field dynamics of black holes. When the perturbation is small compared with the background spacetime, black hole perturbation theory gives a controlled description of both the emitted radiation and its propagation. This framework is particularly important for systems with widely separated scales, such as extreme mass-ratio inspirals~\cite{Sasaki:2003xr,Pound:2021qin}. Their linear response can be expressed through a retarded Green's function, whose convolution with the source determines the observable waveform. \BCrev{The Teukolsky equation governs linear gravitational perturbations of Kerr black holes~\cite{Teukolsky:1973ha}.}

The time-domain response of a black hole contains several physically distinct regimes. The initial disturbance produces an early, prompt response, followed by a ringdown dominated by exponentially damped quasinormal modes and a late-time power-law tail~\cite{Price:1971fb,Leaver:1986gd,Andersson:1996cm}. These regimes are encoded in the analytic structure of the Green's function in the complex-frequency plane. Quasinormal modes appear as poles, while branch points and their associated cuts generate contributions, including the late-time power-law tail~\cite{Casals:2012ng}. Recent analyses have further developed the low-frequency description of tails in Schwarzschild and Kerr spacetimes~\cite{Rosato:2026moe,Casals:2026cko}. In the contour construction of Leaver, a high-frequency contribution must also be considered~\cite{Leaver:1986gd}. Within a post-Minkowskian treatment of Schwarzschild perturbations, however, the prompt response can be recovered from zero-frequency poles, with vanishing high-frequency arcs~\cite{DeAmicis:2026tus}. For odd-parity $\ell=2$ Regge--Wheeler perturbations of Schwarzschild black holes, Rosato and De Amicis~\cite{Rosato:2026yik} obtained the small-frequency prompt response at future null infinity for arbitrary source radii. It includes logarithmic terms from the branch point at $\omega=0$ and a contribution from the positive imaginary axis. The prompt part of the signal is therefore not fully characterized by the usual sum over quasinormal-mode residues and the late-time branch cut alone.

A causal decomposition of the radial Green's function provides a useful way to expose the missing early-time structure. For an observation point outside the source, the Green's function can be written as $G=G^+ + G^-$, where $G^+$ is constructed from the up solution at both radial points and $G^-$ combines the down solution at the source with the up solution at the observer. The two sectors have different analytic continuations in frequency and consequently different branch-cut discontinuities. In Schwarzschild spacetime, this decomposition clarifies how the prompt response supplements the quasinormal-mode and tail contributions to the spectral description~\cite{Su:2026fvj}. The role of direct waves in black hole ringdowns~\cite{Oshita:2025qmn} and the prompt response from plunging sources in Schwarzschild spacetime~\cite{Ma:2026qbq} have also been investigated.\footnote{For both the P\"oschl--Teller potential and Schwarzschild--de Sitter spacetime, the homogeneous solutions have no branch cuts. \BCrev{The Matsubara poles cancel in the sum of the two frequency-domain contributions. Their residues contribute to the early-time response when the two contours close in opposite half-planes~\cite{Kuntz:2025gdq,Arnaudo:2025uos}.}} For a particle plunging into a Schwarzschild black hole, the onset of convergence of the quasinormal-mode sum with constant amplitudes has also been determined~\cite{Kuntz:2026crc}.

Extending this picture to Kerr spacetime introduces several new features. \BCrev{Rotation shifts the frequency at the horizon by an amount proportional to the azimuthal number $m$~\cite{Sasaki:2003xr}. The frequency dependence of the spin-weighted spheroidal harmonics leads to mixing among spherical-harmonic modes~\cite{Berti:2005gp}.} Previous work has examined the pole structure of the Kerr Green's function~\cite{Motohashi:2026mbn}.
More recently, the convergence of the Kerr quasinormal-mode sum has been related to distinct radial bounce locations for the prolate and oblate families~\cite{Arnaudo:2026gtd}. The prolate convergence rate also depends on the polar angles of the source and observer~\cite{Ciattaglia:2026uie}.

Su et al.~\cite{Su:2026gmp} extended the decomposition into $G^+$ and $G^-$ to Kerr spacetime, tested the resulting Green's function against time-domain Teukolsky evolutions, and applied it to an equatorial plunge from the innermost stable circular orbit. We developed our Kerr decomposition independently. Both studies use different contour closures for the two sectors to isolate the prompt response. Here we focus on how the radial discontinuities and the contribution from the origin combine to produce the waveform of a spatially localized source.

Using the Mano--Suzuki--Takasugi (MST) formalism~\cite{Mano:1996vt,Sasaki:2003xr}, we derive explicit expressions for the branch-cut discontinuities and the integral around a small circle centered at $\omega=0$. At future null infinity the negative-imaginary-axis (NIA) contribution vanishes, leaving the positive-imaginary-axis (PIA) integral and the small-circle term. We use the oblate bounce radius of Ref.~\cite{Arnaudo:2026gtd} to set the upper time limit of our comparison. A complementary analysis relates the bounce radius to the convergence of a Kerr Matsubara mode sum under an assumption on the large-order growth of a horizon coefficient~\cite{Motohashi:2026ktx}.

We evaluate these contributions for gravitational perturbations and compare their sum, $G^{E}=G^{\mathcal{C}}+G^{\rm PIA}$, with a time-domain evolution of the Teukolsky equation in horizon-penetrating, hyperboloidal, compactified coordinates~\cite{Ripley:2022ypi}. We localize the source in angle as well as in radius and retain contributions from several spheroidal modes in each spherical projection. This lets us vary the source colatitude at $r'=10M$ and the source radius in the equatorial plane. For $s=-2$ and $m=2$, we quantify the agreement using relative $L^2$ errors in the complex spherical modes $\ell=2,3,4$ at $a/M=0,0.3,0.6,0.9$, without fitting an amplitude or a time shift. We track these errors in ten equal time bins from direct arrival to the oblate threshold.

\section{Green's function}
We work in Boyer--Lindquist coordinates $(t,r,\theta,\varphi)$ on a Kerr background with mass $M$ and spin parameter $a$. The retarded Green's function $G(x|x')$ for a perturbation of integer spin weight $s$ is defined as the solution of the sourced Teukolsky equation
\begin{align}
  \mathcal{T}_{\rm BL} G(t,r,\theta,\varphi|t',r',\theta',\varphi')  &= \frac{4\pi\Sigma}{\sqrt{-g}}\, \delta(t-t')\delta(r-r') \notag\\
  &\quad\times \delta(\theta-\theta')\delta(\varphi-\varphi')
  \label{eq:def-green}
\end{align}
that vanishes for $t<t'$. It inverts the Teukolsky operator in the sense that the spin-$s$ master variable sourced by $T(x)$ is recovered as
\begin{align}
  \psi(x) = \int d^4x'\,\sqrt{-g'}\;G(x|x')\,T(x')\,,
\end{align}
so that the covariant measure $\sqrt{-g'}$ is made explicit by the $\Sigma/\sqrt{-g}$ weight on the right-hand side above. Here, the Teukolsky operator $\mathcal{T}_{\rm BL}$ acts on the spin-$s$ master variable $\psi$ as
\begin{widetext}
\begin{align}
  \mathcal{T}_{\rm BL} \psi & = \left[\frac{(r^2+a^2)^2}{\Delta} - a^2\sin^2\theta\right]\frac{\partial^2\psi}{\partial t^2}
  + \frac{4Mar}{\Delta}\frac{\partial^2\psi}{\partial t\partial\varphi}
  + \left[\frac{a^2}{\Delta} - \frac{1}{\sin^2\theta}\right]\frac{\partial^2\psi}{\partial\varphi^2}
  - \Delta^{-s}\frac{\partial}{\partial r}\left(\Delta^{s+1}\frac{\partial\psi}{\partial r}\right)\notag\\
  &- \frac{1}{\sin\theta}\frac{\partial}{\partial\theta}\left(\sin\theta\frac{\partial\psi}{\partial\theta}\right)
  - 2s\left[\frac{a(r-M)}{\Delta} + \frac{i\cos\theta}{\sin^2\theta}\right]\frac{\partial\psi}{\partial\varphi}
  - 2s\left[\frac{M(r^2-a^2)}{\Delta} - r - ia\cos\theta\right]\frac{\partial\psi}{\partial t}
  + (s^2\cot^2\theta - s)\psi
\end{align}
\end{widetext}
with $\Delta = r^2 - 2Mr + a^2$ and $\Sigma = r^2 + a^2\cos^2\theta$. The metric determinant is given by $g = -\Sigma^2\sin^2\theta$.

We separate the angular dependence by expanding in spin-weighted spheroidal harmonics ${}_sS_{\ell m}(a\omega,\theta)$, which are eigenfunctions of the angular Teukolsky operator at frequency $\omega$. For complex $a\omega$ away from angular exceptional points, we assume completeness at fixed $m$ with the bilinear pairing below. Including the azimuthal Fourier modes gives
\begin{align}
  \sum_{\ell=|s|}^\infty\!\sum_{m=-\ell}^{\ell}\!{}_sS_{\ell m}(a\omega,\theta)\,{}_sS_{\ell m}(a\omega,\theta') e^{im(\varphi-\varphi')} &= \delta(\Omega{-}\Omega')\,.
\end{align}
This relation gives the angular delta function $\delta(\Omega-\Omega')=\delta(\theta-\theta')\delta(\varphi-\varphi')/\sin\theta$ appearing on the right-hand side of the sourced Teukolsky equation. We have used the normalization
\begin{align}
  \int_{0}^{\pi} d\theta \, \sin\theta \, {}_sS_{\ell m}(a\omega,\theta) \, {}_sS_{\ell' m}(a\omega,\theta) = \frac{1}{2\pi}\delta_{\ell\ell'}\,.
  \label{eq:spheroidal_normalization}
\end{align}

In the spherical limit $a\omega\to0$, the spheroidal harmonics reduce to the spin-weighted associated Legendre functions,
\begin{align}
  {}_sS_{\ell m}(0,\theta) = {}_sP_{\ell m}(\cos\theta)\,,
  \label{eq:spheroidal_to_legendre}
\end{align}
from which the spin-weighted spherical harmonics are constructed as
\begin{align}
  {}_sY_{\ell m}(\theta,\varphi) = {}_sP_{\ell m}(\cos\theta)e^{im\varphi}\,.
\end{align}
With the normalization in Eq.~\eqref{eq:spheroidal_normalization}, $\int d\Omega\,|{}_sY_{\ell m}|^2=1$.

Using the completeness relation above and a Fourier transform in $t$ along a contour $\omega\in\mathbb{R}+ic$ with $c>0$, shifted into the upper half-plane to enforce retarded boundary conditions, the Green's function admits the mode-sum representation
\begin{widetext}
\begin{align}
  G(t,r,\theta,\varphi|t',r',\theta',\varphi') = 4\pi \sum_{\ell=|s|}^{\infty} \sum_{m=-\ell}^{\ell} e^{im(\varphi-\varphi')}\int_{-\infty+ic}^{\infty+ic} \frac{d\omega}{2\pi} \, e^{-i\omega (t-t')} \, {}_sS_{\ell m}(a\omega,\theta) \, {}_sS_{\ell m}(a\omega,\theta') \tilde{G}_{\ell m}(\omega; r,r')\,,
  \label{eq:G_modesum}
\end{align}
\end{widetext}
where $\tilde{G}_{\ell m}(\omega; r,r')$ is the radial Green's function obtained as a solution of
\begin{align}
  \bigg[\Delta^{-s}\frac{\mathrm{d}}{\mathrm{d}r}\left(\Delta^{s+1}\frac{\mathrm{d}}{\mathrm{d}r}\right) + \frac{K^2 - 2is(r-M)K}{\Delta} \notag\\
  \qquad + 4is\omega r - \lambda\bigg]\tilde{G}_{\ell m}(\omega; r,r') = -\delta(r-r')\,,
  \label{eq:radial_teuk_GF}
\end{align}
with $K = (r^2+a^2)\omega - am$ and \BCrev{radial separation constant}
\begin{align}
  \BCrev{\lambda = {}_s A_{\ell m}(a\omega) + a^2\omega^2 - 2am\omega\,.}
\end{align}
\BCrev{Here ${}_s A_{\ell m}$ is the angular eigenvalue, with ${}_s A_{\ell m}(0)=\ell(\ell+1)-s(s+1)$~\cite{Berti:2005gp,Su:2026gmp}.}

The homogeneous solutions of the radial Teukolsky equation, with wavenumber $k\coloneqq\omega - ma/(2Mr_+)$ at the horizon, have the asymptotic behavior
\begin{align}
    R^{\rm in}(\omega,r)&\sim
    \begin{cases}
        \Delta^{-s}e^{-ikr_*} & (r_*\to-\infty)\\
        B^{\rm ref}\,r^{-1-2s}e^{i\omega r_*} & \\
        \qquad +\,B^{\rm inc}\,r^{-1}e^{-i\omega r_*} & (r_*\to\infty)
    \end{cases}\\
    R^{\rm up}(\omega,r)&\sim
    \begin{cases}
        C^{\rm up}e^{ikr_*} + C^{\rm ref}\,\Delta^{-s}e^{-ikr_*} & (r_*\to-\infty)\\
        r^{-1-2s}e^{i\omega r_*} & (r_*\to\infty)
    \end{cases}
\end{align}
The down solution is normalized to be purely ingoing at infinity, $R^{\rm down}\sim r^{-1}e^{-i\omega r_*}$. The connection relation is $R^{\rm in}=B^{\rm inc}R^{\rm down}+B^{\rm ref}R^{\rm up}$.
The Wronskian of the up/in pair takes the standard form
\begin{align}
    W(\omega) \coloneqq \Delta^{s+1}\!\left(R^{\rm in}\frac{dR^{\rm up}}{dr} - R^{\rm up}\frac{dR^{\rm in}}{dr}\right) = 2i\omega\,B^{\rm inc}(\omega)\,,
\end{align}
which is independent of $r$. Multiplying Eq.~\eqref{eq:radial_teuk_GF} by $\Delta^s$ gives the source term $-\Delta(r')^s\delta(r-r')$. The radial Green's function is therefore
\begin{align}
    \tilde{G}_{\ell m}(\omega;r,r') &= -\,\frac{\Delta(r')^{s}}{W(\omega)}\,R_{\ell m}^{\rm in}(\omega,r_<)\,R_{\ell m}^{\rm up}(\omega,r_>)\,,
\end{align}
where $r_<=\min(r,r')$ and $r_>=\max(r,r')$.

For the early-time analysis, it is convenient to expose the up/down structure at the source point via $R^{\rm in}=B^{\rm inc}R^{\rm down}+B^{\rm ref}R^{\rm up}$. In the region $r>r'$, the Green's function splits causally as
\begin{align}
    \tilde{G}_{\ell m}(\omega;r,r') &= \tilde G^+_{\ell m}(\omega;r,r') + \tilde G^-_{\ell m}(\omega;r,r')\,,\notag\\
    \tilde G^{-}_{\ell m}(\omega;r,r') &= -\,\frac{\Delta(r')^{s}}{2i\omega}\,R^{\rm down}_{\ell m}(\omega,r')\,R^{\rm up}_{\ell m}(\omega,r)\,,\notag\\
    \tilde G^{+}_{\ell m}(\omega;r,r') &= -\,\frac{\Delta(r')^{s}\,B^{\rm ref}_{\ell m}(\omega)}{2i\omega\,B^{\rm inc}_{\ell m}(\omega)}\,R^{\rm up}_{\ell m}(\omega,r')\,R^{\rm up}_{\ell m}(\omega,r)\,.
    \label{eq:Gminus_split}
\end{align}

\section{Green's function at early times}

\begin{figure*}
  \includegraphics[width=\textwidth]{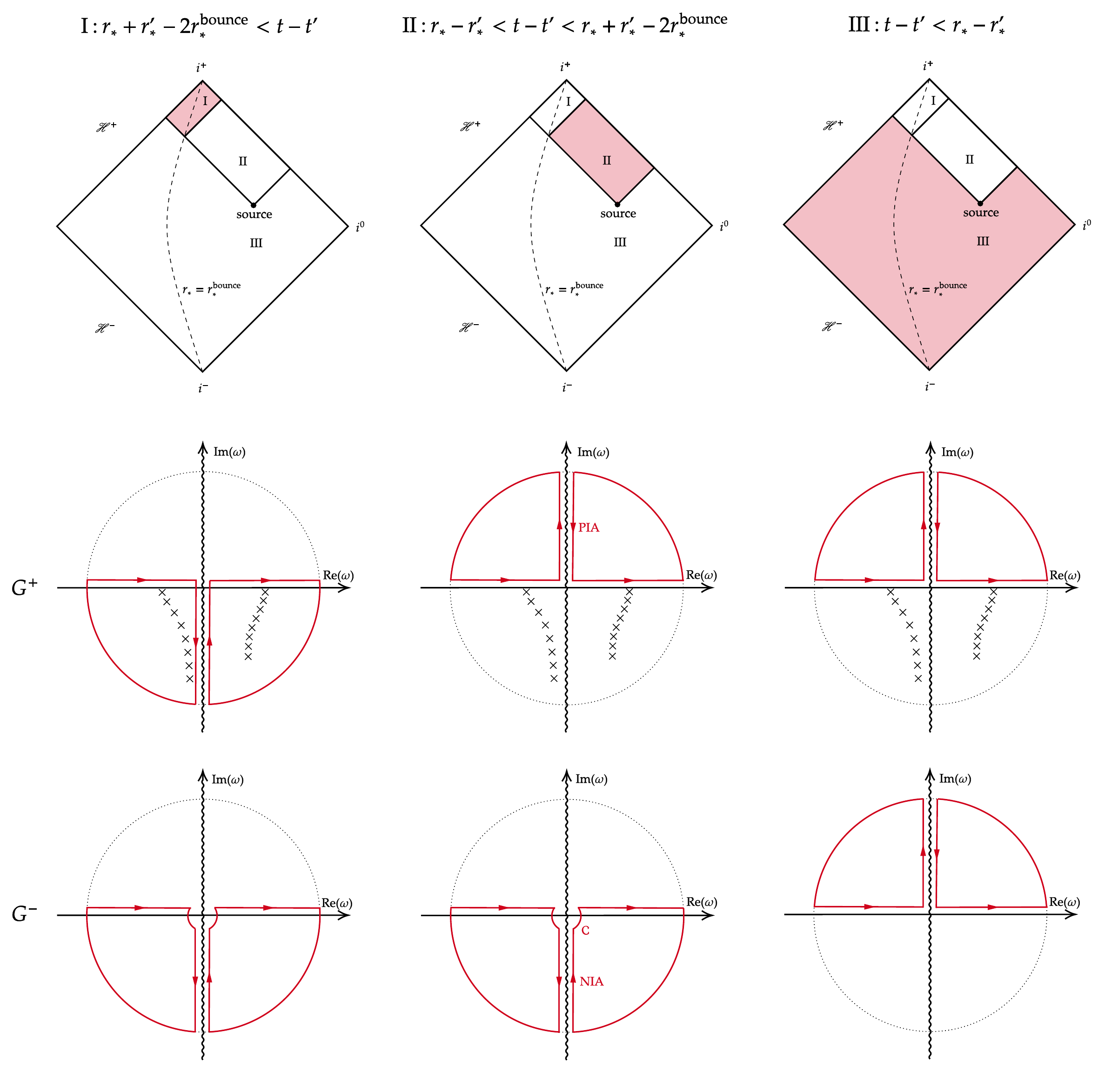}
  \caption{The top row shows the three time intervals selected by the oblate radial phases. The second and third rows show how the frequency contours for $G^+$ and $G^-$ close in each region. The arrows trace the closed contours. Moving the cut segments to the opposite side of the contour identity reverses their orientation in the inverse transform. Black crosses mark quasinormal-mode poles. The bounce location $\rbounce$ is defined in Sec.~\ref{sec:bounce_definition}.}
  \label{fig:contor}
\end{figure*}

\subsection{Oblate bounce location and radial contour closures}
\label{sec:bounce_definition}
In our comparisons, the source and observer lie outside both bounce radii. For nonzero spin, the oblate quasinormal modes then have a later radial convergence threshold than the prolate modes (Eqs.~(67) and (68) of Ref.~\cite{Arnaudo:2026gtd}). We adopt the oblate threshold as our upper time limit. Convergence of the quasinormal-mode sum alone does not justify discarding the large arcs in the inverse Fourier transform.

For the oblate family, let $r^{\rm bounce}_{\rm oblate}$ denote the Boyer--Lindquist radius of the bounce. Its tortoise coordinate is fixed by Eq.~(3) of Ref.~\cite{Arnaudo:2026gtd},
\begin{align}
  \rbounce \coloneqq r_*(r^{\rm bounce}_{\rm oblate}) = \operatorname{Re} r_*(ia)\,.
  \label{eq:oblate_bounce}
\end{align}
We use the tortoise coordinate of Eq.~\eqref{eq:tortoise_convention} for both the source and the bounce.

As in the causal decomposition of the radial Green's function in Schwarzschild spacetime~\cite{Su:2026fvj}, we consider an observation point outside a source, with $r>r'$ and $r'_\ast>\rbounce$. We assume that the leading large-$|\omega|$ phases of the Fourier integrands of $G^+$ and $G^-$ behave as $e^{-i\omega[(t-t')-(r_\ast+r'_\ast-2\rbounce)]}$ and $e^{-i\omega[(t-t')-(r_\ast-r'_\ast)]}$, respectively. The Penrose diagrams in the top row of Fig.~\ref{fig:contor} show the three regions implied by these phases. The second and third rows give the corresponding contour deformations for $G^+$ and $G^-$, respectively.
\begin{enumerate}
  \item[III.] For $t-t'<r_\ast-r'_\ast$, both radial contours close in the upper half-plane. The jumps of $G^+$ and $G^-$ across the positive imaginary axis cancel.
  \item[II.] For $r_\ast-r'_\ast<t-t'<r_\ast+r'_\ast-2\rbounce$, the $G^+$ contour closes in the upper half-plane, while the $G^-$ contour closes in the lower half-plane. We use these closures to compute the prompt response.
  \item[I.] For $t-t'>r_\ast+r'_\ast-2\rbounce$, both radial contours close in the lower half-plane. The sum receives contributions from the quasinormal-mode poles of $G^+$ and the negative-imaginary-axis cut.
\end{enumerate}
For a Schwarzschild source outside the peak of the potential barrier, the large-frequency phases have a simple interpretation. The $G^-$ phase corresponds to radiation propagating directly outward. The $G^+$ phase corresponds to radiation that initially propagates inward and is scattered back toward infinity~\cite{Rosato:2026moe}.

In Kerr, an outgoing equatorial light ray with zero axial angular momentum can arrive before the radial start time $t-t'=r_*-r'_*$ (Eqs.~(24) and (68) of Ref.~\cite{Arnaudo:2026gtd} \BCrev{and Eqs.~(44)--(45) of Ref.~\cite{Ciattaglia:2026uie}}). Causality alone therefore does not require $G=0$ throughout region~III. The oblate bounce sets the end of our comparison interval.

We evaluate the prompt response in the comparison interval $r_\ast-r'_\ast<t-t'<r_\ast+r'_\ast-2\rbounce$, or equivalently $-r'_\ast<u-t'<r'_\ast-2\rbounce$ with $u=t-r_\ast$. On the PIA, the Fourier factor and the field-point outgoing asymptotic give $e^{\sigma(u-t')}$, but convergence depends on the full integrand, including the source-point radial solution, the discontinuity coefficient, and the angular functions. The sign of $u-t'$ alone therefore does not determine convergence. A uniform large-frequency justification of the contour-closing prescription in Kerr is deferred to future work, as discussed in Sec.~\ref{sec:discussion}. 

To see why only radial cuts enter the deformation, consider the spheroidal sum in Eq.~\eqref{eq:G_modesum}. At fixed $m$, analytic continuation around an angular exceptional point interchanges two spheroidal eigenvalues and their angular projectors~\cite{Su:2026gmp}. In Eq.~\eqref{eq:Gminus_split}, each radial factor $\tilde G^{\pm}_{\ell m}$ depends on $\ell$ only through the separation constant $\lambda$. On a fixed radial sheet, away from radial singularities, the two radial factors for a given sign therefore exchange along with their projectors. The two complete summands are simply permuted, so the angular discontinuity cancels separately in the sums for $G^+$ and $G^-$. This cancellation holds for the full spheroidal sum at fixed $m$. We truncate only after this cancellation. The numerical projection retains $\ell'=2,\ldots,5$, so it need not hold for a pair split by the cutoff.

We denote the retarded Green's function in this interval by $G^E$. Under the stated assumptions, deforming the contour in Eq.~\eqref{eq:G_modesum} gives two cut integrals, along the positive and negative imaginary axes, and an integral along a small circle $\mathcal C_\varepsilon$ of radius $\varepsilon>0$ centered on $\omega=0$. The cut integrals begin at $|\omega|=\varepsilon$. Their sum with the circle term gives
\begin{widetext}
\begin{align}
  G^E(t,r,\theta,\varphi|t',r',\theta',\varphi') &= G^{\rm PIA}(t,r,\theta,\varphi|t',r',\theta',\varphi') + G^{\rm NIA}(t,r,\theta,\varphi|t',r',\theta',\varphi') + G^{\mathcal{C}}(t,r,\theta,\varphi|t',r',\theta',\varphi')
\end{align}
where
\begin{align}
  G^{\rm PIA}(t,r,\theta,\varphi|t',r',\theta',\varphi') &\coloneqq 4\pi\sum_{\ell m}e^{im(\varphi-\varphi')}\int_{\rm PIA} \frac{d\omega}{2\pi}\, e^{-i\omega (t-t')}\, \delta \tilde{G}_{\ell m}^+(\omega; r, r')\, {}_{s}S_{\ell m}(a\omega,\theta)\,{}_{s}S_{\ell m}(a\omega,\theta') \notag\\
  G^{\rm NIA}(t,r,\theta,\varphi|t',r',\theta',\varphi') &\coloneqq 4\pi\sum_{\ell m}e^{im(\varphi-\varphi')}\int_{\rm NIA} \frac{d\omega}{2\pi}\, e^{-i\omega (t-t')}\, \delta \tilde{G}_{\ell m}^-(\omega; r, r')\, {}_{s}S_{\ell m}(a\omega,\theta)\,{}_{s}S_{\ell m}(a\omega,\theta') \notag\\
  G^{\mathcal{C}}(t,r,\theta,\varphi|t',r',\theta',\varphi') &\coloneqq 4\pi\sum_{\ell m}e^{im(\varphi-\varphi')}\oint_{\mathcal C_\varepsilon} \frac{d\omega}{2\pi}\, e^{-i\omega (t-t')}\, \tilde{G}^-_{\ell m}(\omega; r,r')\, {}_{s}S_{\ell m}(a\omega,\theta)\,{}_{s}S_{\ell m}(a\omega,\theta')\,.
  \label{eq:Greens}
\end{align}
The superscripts $\pm$ label the two terms in Eq.~\eqref{eq:Gminus_split}. On either cut, we define the discontinuity as the value on the right bank minus that on the left,
\begin{equation*}
  \delta\tilde G^{\pm}_{\ell m}(\omega;r,r')
  \coloneqq \lim_{\eta\to 0^+}
  \bigl[\tilde G^{\pm}_{\ell m}(\omega+\eta;r,r')
       -\tilde G^{\pm}_{\ell m}(\omega-\eta;r,r')\bigr].
\end{equation*}
\end{widetext}
To track the signs, move the original Fourier contour to the real axis with a clockwise semicircle above the origin, traversed from $-\varepsilon$ to $+\varepsilon$. Deforming the two real rays into the upper half-plane for $G^+$ gives $+i\,d\sigma$ on the PIA. Deforming them into the lower half-plane for $G^-$ gives $-i\,d\sigma$ on the NIA. In each case $\sigma$ runs from $\varepsilon$ to infinity. The upper bypass of $G^+$ cancels in the deformation. For $G^-$, the original bypass and the reversed lower semicircle form the clockwise circle $\mathcal C_\varepsilon$, on which the integrand contains $\tilde G^-$ itself. Defining the monodromy jumps
\begin{align}
  \delta R^{\rm down}(\omega) &\coloneqq R^{\rm down}(\omega,r) - R^{\rm down}(\omega\,e^{-2\pi i},r) \notag\\
  &= i\,\tilde{q}(\omega)\,R^{\rm up}(\omega,r),
  \label{eq:monodromy_down}\\
  \delta R^{\rm up}(\omega) &\coloneqq R^{\rm up}(\omega,r) - R^{\rm up}(\omega\,e^{2\pi i},r) \notag\\
  &= i\,q(\omega)\,R^{\rm down}(\omega,r),
  \label{eq:monodromy_up}
\end{align}
introduces the branch-cut strengths $q$ and $\tilde q$. On the NIA, $i q$ is the coefficient of the down solution in the jump of the up solution. Its MST expression is given in Eqs.~(5.4) and (5.21) of Ref.~\cite{Casals:2016soq}. On the PIA, $i\tilde q$ is the coefficient of the up solution in the jump of the down solution. Continuing the down solution in the opposite direction gives the second expression below in our unit-transmission normalization. The corresponding radial Stokes multipliers are given in Eq.~(65) of Ref.~\cite{Nasipak:2024icb}. With the MST amplitudes $A_\pm^\nu$ of Ref.~\cite{Sasaki:2003xr}, we obtain
\begin{align}
  q(\omega) &= i\,\frac{A_+^\nu}{A_-^\nu}\,\omega^{2s}\,\eps^{-2i\eps}\,e^{i\eps(1-\kappa)}\,\bigl(1 - e^{2\pi(\eps - i\nu)}\bigr),
  \label{eq:q_MST}\\
  \tilde{q}(\omega) &= i\,\frac{A_-^\nu}{A_+^\nu}\,\omega^{-2s}\,\eps^{2i\eps}\,e^{-i(1-\kappa)\eps}\,\bigl(1 - e^{2\pi(\eps + i\nu)}\bigr).
  \label{eq:qtilde_MST}
\end{align}
Here $\epsilon=2M\omega$ is the dimensionless frequency, $\kappa=\sqrt{1-a^2/M^2}$, and $\nu$ is the renormalized angular momentum. The mode labels $(s,\ell,m)$ on $A_\pm^\nu$, $q$, and $\tilde q$ are suppressed.

Inserting the monodromy relations \eqref{eq:monodromy_down}--\eqref{eq:monodromy_up} into the up/up and down/up sectors of \eqref{eq:Gminus_split} gives the PIA and NIA discontinuities.
$B^{\rm inc}$ and $R^{\rm up}$ do not jump across the PIA, and $B^{\rm ref}$ and $R^{\rm down}$ do not jump across the NIA. The discontinuity of $B^{\rm ref}$ across the PIA is given by
\begin{align}
  \delta B^{\rm ref} = \frac{W[R^{\rm in},\delta R^{\rm down}]}{-2i\omega} = -i\tilde{q} B^{\rm inc}\,,
\end{align}
which gives the jumps of $\tilde G^+$ on the PIA and $\tilde G^-$ on the NIA,
\begin{align}
  \delta \tilde{G}^+_{\ell m}(\omega;r,r') &= -\frac{\Delta(r')^{s}\,\delta B^{\rm ref}_{\ell m}(\omega)}{2i\omega B^{\rm inc}_{\ell m}}\,R_{\ell m}^{\rm up}(\omega,r)\,R_{\ell m}^{\rm up}(\omega,r') \notag\\
  &= \frac{\Delta(r')^{s}\,\tilde{q}(\omega)}{2\omega}\,R_{\ell m}^{\rm up}(\omega,r)\,R_{\ell m}^{\rm up}(\omega,r')\,,\\
  \delta \tilde{G}^-_{\ell m}(\omega;r,r') &= -\frac{\Delta(r')^{s}}{2i\omega}\,R_{\ell m}^{\rm down}(\omega,r') \delta R_{\ell m}^{\rm up}(\omega,r) \notag\\
  &= -\frac{\Delta(r')^{s}\,q(\omega)}{2\omega}\,R_{\ell m}^{\rm down}(\omega,r) R_{\ell m}^{\rm down}(\omega,r')\,.
\end{align}

To evaluate the radiation at future null infinity, we substitute the leading large-$r$ behavior of the field-point factor; the expressions below are therefore the asymptotic ($\mathscr{I}^+$) amplitudes of $G^E$, not the exact Green's function at finite $r$. The integrands reduce to
\begin{align}
  \delta \tilde{G}^+_{\ell m} &\;\xrightarrow{r\to\infty}\; \frac{\Delta(r')^{s}\,\tilde{q}(\omega)\,R_{\ell m}^{\rm up}(\omega,r')\,r^{-1-2s}\,e^{i\omega r_\ast}}{2\omega},
  \label{eq:PIA_jump_asymptotic}\\
  \delta \tilde{G}^-_{\ell m} &\;\xrightarrow{r\to\infty}\; -\frac{\Delta(r')^{s}\,q(\omega)\,R_{\ell m}^{\rm down}(\omega,r')\,r^{-1}\,e^{-i\omega r_\ast}}{2\omega}.
\end{align}

Parametrize the cuts by $\omega=i\sigma$ on the PIA and $\omega=-i\sigma$ on the NIA with $\sigma>0$, and introduce the retarded and advanced null coordinates
\begin{equation}
  u \;=\; t-r_\ast, \qquad v \;=\; t+r_\ast.
\end{equation}
Substituting Eq.~\eqref{eq:PIA_jump_asymptotic} into Eq.~\eqref{eq:Greens}, we obtain the PIA contribution
\begin{align}
  G^{\rm PIA} &= r^{-1-2s}\sum_{\ell m}e^{im(\varphi-\varphi')} \notag\\
              &\times \int_{\varepsilon}^{\infty}\!d\sigma\,\frac{\Delta(r')^{s}\,\tilde{q}(i\sigma)\,R_{\ell m}^{\rm up}(i\sigma,r')}{\sigma} \notag\\
              &\times\,e^{\sigma (u - t')}\,{}_sS_{\ell m}(ia\sigma,\theta)\,{}_sS_{\ell m}(ia\sigma,\theta')\,.
  \label{eq:G_PIA}
\end{align}
Assuming the NIA integral converges, we take $v\to\infty$ at fixed $u$ and $\varepsilon>0$ to obtain
\begin{align}
  G^{\rm NIA}&=-\,r^{-1}\sum_{\ell m}e^{im(\varphi-\varphi')} \notag\\
             &\times \int_{\varepsilon}^{\infty}\!d\sigma\,\frac{\Delta(r')^{s}\,q(-i\sigma)\,R_{\ell m}^{\rm down}(-i\sigma,r')}{\sigma} \notag\\
             &\times\,e^{-\sigma (v - t')}\,{}_sS_{\ell m}(-ia\sigma,\theta)\,{}_sS_{\ell m}(-ia\sigma,\theta') \notag\\
             &\xrightarrow{v\to\infty}\;0\,.
  \label{eq:G_NIAzero}
\end{align}

To project onto the spin-weighted spherical-harmonic basis, we integrate against $({}_sY_{\ell m}(\theta,\varphi))^*$ on the field sphere. The projected Green's function for the positive imaginary-axis contribution is then given by
\begin{align}
  &G^{\rm PIA}_{\ell m} \coloneqq \int G^{\rm PIA}\,({}_sY_{\ell m}(\theta,\varphi))^*\,d\Omega \notag\\
  &\quad= r^{-1-2s}\,e^{-im\varphi'}\sum_{\ell'} \int_{\varepsilon}^{\infty}\!d\sigma\,\frac{\Delta(r')^{s}\,\tilde{q}(i\sigma)\,R_{\ell' m}^{\rm up}(i\sigma,r')}{\sigma} \notag\\
  &\qquad\times\,e^{\sigma (u - t')}\,{}_s c_{\ell \ell' m}(ia\sigma)\,{}_sS_{\ell' m}(ia\sigma,\theta')\,,
  \label{eq:G_PIA_lm}
\end{align}
where the sum starts at $\ell_{\min}=\max(|s|,|m|)$ and the mixing coefficient is
\begin{align}
  {}_sc_{\ell \ell'm}(c) &\coloneqq \int d\Omega\, ({}_sY_{\ell m}(\theta,\varphi))^*\,{}_sS_{\ell' m}(c,\theta)e^{im\varphi} \notag\\
  &= 2\pi\int_{-1}^{1} d\cos\theta\, {}_sP_{\ell m}(\cos\theta)\,{}_sS_{\ell' m}(c,\theta)\,.
\end{align}
Combining the normalization in Eq.~\eqref{eq:spheroidal_normalization} with the spherical limit in Eq.~\eqref{eq:spheroidal_to_legendre}, we obtain the orthogonality relation for the spin-weighted associated Legendre functions,
\begin{align}
  2\pi\int_{-1}^{1} d\cos\theta\, {}_sP_{\ell m}(\cos\theta)\,{}_sP_{\ell' m}(\cos\theta) = \delta_{\ell\ell'}\,.
  \label{eq:legendre_orthogonality}
\end{align}
As $a\omega\to0$, ${}_sc_{\ell\ell'm}(a\omega)\to\delta_{\ell\ell'}$ and the angular projection becomes diagonal. The full Schwarzschild limit requires $a\to0$.

For the small-circle contribution at future null infinity, we use on the right semicircle the branch of $R^{\rm down}_{\ell m}$ obtained by analytic continuation from positive real frequencies within $\operatorname{Re}\omega>0$. We specify the values on the left semicircle using $\omega\mapsto-\omega^*$ and the radial symmetry
\begin{align}
 R^{\rm down}_{\ell m}(-\omega^*,r)
 =\left[R^{\rm down}_{\ell,-m}(\omega,r)\right]^*.
\end{align}
The two semicircular arcs are parametrized as
\begin{align*}
 \mathcal C_{\varepsilon,R}:\quad &\omega=\varepsilon e^{i\phi},
 &\phi:\; \frac{\pi}{2}\longrightarrow-\frac{\pi}{2},\\
 \mathcal C_{\varepsilon,L}:\quad &\omega=-\varepsilon e^{-i\phi},
 &\phi:\; -\frac{\pi}{2}\longrightarrow\frac{\pi}{2}.
\end{align*}
We traverse both arcs clockwise. At each endpoint on the imaginary axis, we take the one-sided limit from the corresponding half-plane. The radial function on $\mathcal C_{\varepsilon,L}$ is evaluated using the reflection relation above, whereas the angular factors retain the projected azimuthal index $m$ and are evaluated at the reflected frequency. After projection onto the spin-weighted spherical-harmonic basis, the result is
\begin{widetext}
\begin{align}
  G_{\ell m}^\mathcal{C} = r^{-1-2s}\Delta(r')^{s}\,e^{-im\varphi'}\,\sum_{\ell'=\ell_{\min}}^{\infty} \int_{-\pi/2}^{\pi/2} d\phi\, \bigg(R_{\ell' m}^{\rm down}(\varepsilon e^{i\phi},r')\,e^{-i\varepsilon e^{i\phi}(u-t')}\,{}_s c_{\ell \ell' m}(a\varepsilon e^{i\phi})\,{}_sS_{\ell' m}(a \varepsilon e^{i\phi},\theta')\notag\\
  +(R_{\ell' -m}^{\rm down}(\varepsilon e^{i\phi},r'))^*\,e^{i\varepsilon e^{-i\phi}(u-t')}\,{}_s c_{\ell \ell' m}(-a\varepsilon e^{-i\phi})\,{}_sS_{\ell' m}(-a \varepsilon e^{-i\phi},\theta')\bigg)\,.
\end{align}
\end{widetext}
In the Schwarzschild limit $a\to0$, this expression simplifies to
\begin{align}
  G_{\ell m}^\mathcal{C} \to & 2 r^{-1-2s}\Delta(r')^{s}\,e^{-im\varphi'} {}_sP_{\ell m}(\cos\theta') \notag\\
  \qquad\times & \int_{-\pi/2}^{\pi/2}d\phi\,\Re\left[R_{\ell m}^{\rm down}(\varepsilon e^{i\phi},r')\,e^{-i\varepsilon e^{i\phi}(u-t')}\right]\,.
\end{align}


%

\subsection{Radiative amplitudes at future null infinity}
The projected Green's functions above retain the leading field-point factor $r^{-1-2s}$. We define the finite radiative amplitudes at fixed retarded time $u$ by
\begin{align}
 \mathcal{G}^{X}_{\ell m}(u|x')
 &\coloneqq\lim_{r\to\infty}r^{1+2s}
 G^{X}_{\ell m}(t=u+r_*,r|x')\notag\\
 &=\lim_{r\to\infty}r\Delta^s
 G^{X}_{\ell m}(t=u+r_*,r|x'),
 \label{eq:radiative_amplitude}
\end{align}
where $X\in\{E,\mathcal{C},\mathrm{PIA},\mathrm{NIA}\}$, $x'$ denotes the fixed source event, and the second equality follows from $\Delta/r^2\to1$. With the radial contour closures of Sec.~\ref{sec:bounce_definition},
\begin{align}
 \mathcal{G}^{E}_{\ell m}
 =\mathcal{G}^{\mathcal{C}}_{\ell m}
  +\mathcal{G}^{\mathrm{PIA}}_{\ell m}
\end{align}
at $\mathscr{I}^+$. In particular, for $s=-2$, the radiative amplitude is the coefficient of the $r^3$ behavior of $G_{\ell m}$.

\section{Comparison with time-domain simulations}
\label{sec:simulation}

\subsection{Horizon-penetrating hyperboloidal coordinates}

We compute the Green's function in the time domain by solving \eqref{eq:def-green}. We introduce the horizon-penetrating hyperboloidal coordinates (HPHC) to solve the time-domain Teukolsky equation. First, the master variable is rescaled to absorb the spin-weight factor $\Delta^s$ and the leading $r^{-1}$ falloff at $\mathscr{I}^+$:
\begin{align}
  \Psi = r\Delta^s\psi\,.
\end{align}
For the impulsive source defining the Green's function, this rescaling gives the radiative amplitude in Eq.~\eqref{eq:radiative_amplitude} at $\mathscr{I}^+$. The analytic and numerical amplitudes are compared after the time and azimuthal-coordinate transformations in Sec.~\ref{sec:time_phase_shift}.
Second, the Boyer--Lindquist coordinates $(t,r,\theta,\varphi)$ are replaced by the horizon-penetrating ingoing Kerr coordinates $(\tilde t,r,\theta,\phi)$ through
\begin{align}
  d\tilde t \coloneqq dt + \frac{2Mr}{\Delta}\,dr,\qquad d\phi \coloneqq d\varphi + \frac{a}{\Delta}\,dr\,.
  \label{eq:HPHC_coord}
\end{align}
\begin{samepage}
Finally, the hyperboloidal time $\tau$ and compactified radial coordinate $\rho$ are introduced through a height function $h(r)$:
\begin{align}
  d\tau \coloneqq d\tilde t + \frac{dh}{dr}\,dr,\qquad \frac{dh}{dr} = -1 - \frac{4M}{r},\qquad \rho \coloneqq \frac{1}{r},
  \label{eq:HPHC_hyperboloidal}
\end{align}
so that the $\tau=\mathrm{const}$ slices are horizon-penetrating and hyperboloidal and meet $\mathscr{I}^+$ at $\rho=0$.
\end{samepage}

Using the completeness relation
\begin{align}
  \delta(\phi-\phi') = \frac{1}{2\pi}\sum_m e^{im(\phi-\phi')}\,,
\end{align}
and expanding the master variable in the same basis,
\begin{align}
  \Psi(\tau,\rho,\theta,\phi) = \sum_m \Psi_m(\tau,\rho,\theta)\, e^{im\phi}\,,
\end{align}
we decouple the problem into independent $m$-modes by replacing $\partial_\phi\to+im$.

In these coordinates, the sourced Teukolsky equation becomes
\begin{align}
  \mathcal{T}_{\rm HPHC}^m \Psi_m = \frac{2\rho\Delta^s}{\sin\theta
  }\,e^{-im\phi'}\delta(\tau-\tau')\delta(\rho-\rho')\delta(\theta-\theta')\,.
  \label{eq:HPHC}
\end{align}
With the $e^{im\phi}$ convention above, Eq.~(11) of Ref.~\cite{Ripley:2022ypi} gives the $m$-mode HPHC operator
\begin{widetext}
\begin{align}
  \mathcal{T}^m_{\rm HPHC}\Psi_m &= \alpha\partial_\tau^2\Psi_m - \rho^4\Delta\,\partial_\rho^2\Psi_m - {}_s\!\slashed{\Delta}\Psi_m \notag\\
  &\quad - 2\left[1 + (a^2 - 8M^2)\rho^2 + 4a^2M\rho^3\right]\partial_\tau\partial_\rho\Psi_m + 2iam\rho^2\partial_\rho\Psi_m + 2iam(1 + 4M\rho)\partial_\tau\Psi_m \notag\\
  &\quad + 2\left[s(-2M + ia\cos\theta) + (4M^2\{s+2\} - a^2)\rho - 6Ma^2\rho^2\right]\partial_\tau \Psi_m\notag\\
  &\quad + 2\left[-1 - s + (s+3)M\rho - 2a^2\rho^2\right]\rho\,\partial_\rho\Psi_m + 2iam\rho\,\Psi_m + 2(Ms + M - a^2\rho)\rho\,\Psi_m \,.
  \label{eq:teuklsky-operator}
\end{align}
\end{widetext}
where
\begin{align}
  \alpha &\coloneqq 16M^2 - a^2\sin^2\theta \notag\\
    &\quad + 8M(4M^2 - a^2)\rho - 16a^2M^2\rho^2\,,\\
  {}_s\!\slashed{\Delta}\Psi_m &\coloneqq \frac{1}{\sin\theta} \partial_\theta\left(\sin\theta\,\partial_\theta\Psi_m\right) \notag\\
    &\quad +\left(s-\frac{(m+s\cos\theta)^2}{\sin^2\theta}\right)\Psi_m.
\end{align}
Integrating Eq.~\eqref{eq:HPHC} across the impulse at $\tau=\tau'$ and using $\Psi_m=0$ for $\tau<\tau'$ gives
\begin{align}
  \left.\alpha\partial_\tau \Psi_m\right|_{\tau=\tau'{}^+} = \frac{2\rho\Delta^s}{\sin\theta}e^{-im\phi'}\delta(\rho-\rho')\delta(\theta-\theta')\,.
  \label{eq:initial_data}
\end{align}
The field itself is continuous, so
\begin{align}
  \left.\Psi_m\right|_{\tau=\tau'} = 0\,.
  \label{eq:initial_continuity}
\end{align}
The $m$-mode Green's function is thus obtained by solving the homogeneous HPHC equation,
\begin{align}
  \mathcal{T}_{\rm HPHC}^m \Psi_m = 0\,,
\end{align}
with the initial data given by Eqs.~\eqref{eq:initial_data} and \eqref{eq:initial_continuity}.

\subsection{Discrete delta function}
\label{sec:discrete_delta}
In a numerical simulation of the Green's function, the delta function must be approximated on the computational grid. For the angular coordinate $x=\cos\theta$, the source distribution is $\delta(\theta-\theta')/\sin\theta=\delta(x-x')$. At fixed $(s,m)$ we represent this distribution in the spin-weighted angular basis used by the evolution code:
\begin{align}
  D_{\ell_{\rm max}}^{sm}(x,x')
  \coloneqq2\pi\sum_{\ell=\max(|s|,|m|)}^{\ell_{\rm max}}
  {}_sP_{\ell m}(x){}_sP_{\ell m}(x').
  \label{eq:angular_delta}
\end{align}
This kernel reproduces evaluation at $x'$ under integration with $dx$ for functions in the retained angular subspace. The pole source is implemented by evaluating this finite kernel at $x'=1$, avoiding division by $\sin\theta'$.

For the radial coordinate, we use a discrete approximation to the delta function. For a smooth function $F(\rho)$, its integral against the delta function is
\begin{align}
  \int d\rho \, F(\rho)\delta(\rho-\rho') = F(\rho')\,.
\end{align}
In the numerical implementation, this integral is replaced by a weighted sum over the grid points:
\begin{align}
  h \sum_i w_i F(\rho_i) \approx F(\rho')\,.
\end{align}
This expression can be interpreted as a Lagrange interpolation formula for $F(\rho)$ at $\rho'$. On a uniform grid of spacing $h$, the weights $w_i$ are then given by
\begin{align}
  w_i = \frac{1}{h}\prod_{j\neq i} \frac{\rho' - \rho_j}{\rho_i - \rho_j}\,.
\end{align}
In our simulation, the delta function is approximated using the four grid points surrounding $\rho'$.

\subsection{Time and phase shifts}
\label{sec:time_phase_shift}
We use Boyer--Lindquist coordinates for the analytic Green's function and HPHC coordinates for the simulation. The coordinate relations \eqref{eq:HPHC_coord} and \eqref{eq:HPHC_hyperboloidal} give
\begin{align}
  \tau - \tau'
  &= t - t' + \int_{r'}^r d\bar{r} \left(\frac{2M\bar{r}}{\Delta(\bar{r})}-1-\frac{4M}{\bar{r}}\right)\,.
\end{align}
Introducing the retarded time $u=t-r_\ast$ simplifies this relation to
\begin{align}
  \tau-\tau' &= u-u' + I_\tau\,,
\end{align}
where
\begin{align}
  I_\tau &\coloneqq \int_{r'}^r d\bar{r} \left(\frac{4M\bar{r}}{\Delta(\bar{r})}-\frac{4M}{\bar{r}}\right)\notag\\
  &= \frac{4M}{r_+-r_-}\left(r_+\log\frac{1-r_+/r}{1-r_+/r'}-r_-\log\frac{1-r_-/r}{1-r_-/r'}\right)\,.
\end{align}
For an observer at future null infinity, the time shift $I_\tau$ reduces to
\begin{align}
  I_\tau &\to I_\tau^\infty=\frac{4M}{r_+-r_-}\left(r_+\log\frac{r'}{r'-r_+}-r_-\log\frac{r'}{r'-r_-}\right)\,.
\end{align}

Since $u'=t'-r_*'$, the time-axis conversion at $\mathscr{I}^+$ is
\begin{align}
  \tau-\tau'=(u-t')+r_*'+I_\tau^\infty.
\end{align}
Thus the prompt window $-r_*'<u-t'<r_*'-2\rbounce$ corresponds to
$I_\tau^\infty<\tau-\tau'<I_\tau^\infty+2(r_*'-\rbounce)$. We use the tortoise-coordinate convention
\begin{align}
 r_*(r)=r+\frac{2M}{r_+-r_-}
 \left[r_+\log\frac{r-r_+}{2M}-r_-\log\frac{r-r_-}{2M}\right],
 \label{eq:tortoise_convention}
\end{align}
where $r_\pm=M\pm\sqrt{M^2-a^2}$ and $|a|<M$.

The azimuthal coordinates are similarly related by a shift $I_\phi$:
\begin{align}
  \phi - \phi' &= \varphi - \varphi' + I_\phi\,,
\end{align}
where
\begin{align}
  I_\phi \coloneqq \frac{a}{r_+-r_-}\log\frac{(r-r_+)(r'-r_-)}{(r-r_-)(r'-r_+)}\,.
\end{align}
At future null infinity, the azimuthal shift simplifies to
\begin{align}
  I_\phi &\to I_\phi^\infty=\frac{a}{r_+-r_-}\log\frac{r'-r_-}{r'-r_+}\,.
\end{align}
We choose the azimuthal origins so that $\varphi'=\phi'=0$. The source phases are then unity, and the coordinate transformation contributes $e^{-imI_\phi^\infty}$.

\subsection{Results}

We run numerical simulations and compare the results with the analytic Green's function. To calculate the analytic Green's function, we develop a Julia package \texttt{Teukolsky.jl}~\cite{ManitaTeukolsky} that implements the homogeneous solutions of the Teukolsky equation using the Mano--Suzuki--Takasugi method~\cite{Mano:1996vt}. This package is based on the original Mathematica package \texttt{Teukolsky}~\cite{BHPToolkitTeukolsky} and evaluates the MST series using adaptive-precision arithmetic.

We evolve the initial data of Sec.~\ref{sec:discrete_delta} from $\tau'=0$ using a modified version of \texttt{TeukEvolution.jl}~\cite{TeukEvolution,Zhu:2023mzv}. The code solves the homogeneous Teukolsky equation in HPHC coordinates using radial finite differences and a polar pseudospectral method.

\begin{figure*}[!t]
  \includegraphics[width=\textwidth]{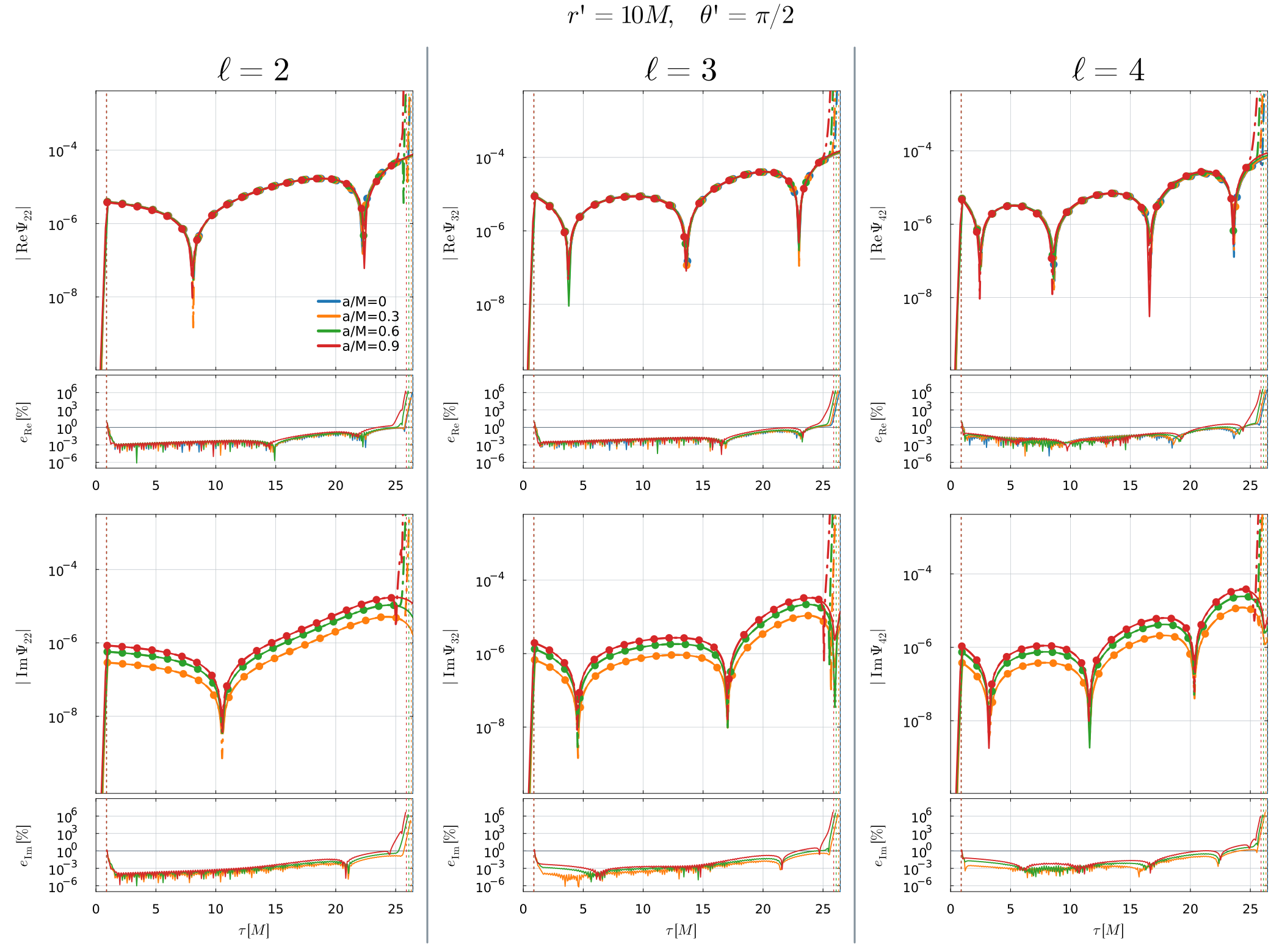}
  \caption{Time-domain simulation (solid) and analytic prompt response (dash-dotted with markers) for $r'=10M$, $\theta'=\pi/2$, $n_x=300$, and $n_y=40$. The source acts at $\tau'=0$. The upper and lower rows show $|\operatorname{Re}\Psi_{\ell 2}|$ and $|\operatorname{Im}\Psi_{\ell 2}|$, respectively. The imaginary part vanishes at $a=0$ and is absent on the log scale. Dotted lines bound each spin's comparison interval (Sec.~\ref{sec:bounce_definition}). The strips show the absolute real and imaginary parts of the complex residual in percent of the simulated mode's root-mean-square amplitude over that entire interval. The darker horizontal line marks $1\%$.}
  \label{fig:overlay_r10_thpi2_nx300_ny40}
\end{figure*}

Figure~\ref{fig:overlay_r10_thpi2_nx300_ny40} compares the analytic early-time Green's function $\mathcal{G}^{E}_{\ell m}=\mathcal{G}^{\mathcal{C}}_{\ell m}+\mathcal{G}^{\rm PIA}_{\ell m}$ with the time-domain simulation for the four spins $a/M=0.0, 0.3, 0.6$ and $0.9$ and the modes $\ell=2,3,4$ with $m=2$ and $s=-2$, at the source position $r'=10M$, $\theta'=\pi/2$. We omit the factor $r^{-1-2s}$ in Eq.~\eqref{eq:G_PIA_lm} to obtain $\mathcal{G}_{\ell m}^{\rm PIA}$.
We use $n_x=300$ and $n_y=40$ for all three figures. For the initial data in Eq.~\eqref{eq:initial_data}, this gives $\ell_{\max}=25$ in the angular delta function~\eqref{eq:angular_delta}. The spheroidal sum in the analytic waveform retains $\ell'=2,\ldots,5$. At the source, we evaluate each spheroidal harmonic by summing its expansion in spin-weighted spherical harmonics over $j=2,\ldots,10$.

We extract the spherical modes $\Psi_{\ell 2}$ at $\mathscr{I}^{+}$ in the numerical polar basis $(-1)^\ell\sqrt{2\pi}\,{}_{-2}P_{\ell 2}(-y)$, where $y=-\cos\theta$. Before taking real and imaginary parts, we apply the shifts of Sec.~\ref{sec:time_phase_shift} and the normalization factor $(-1)^\ell/\sqrt{2\pi}$ to the analytic modes.

\begin{figure*}[!t]
  \includegraphics[width=\textwidth]{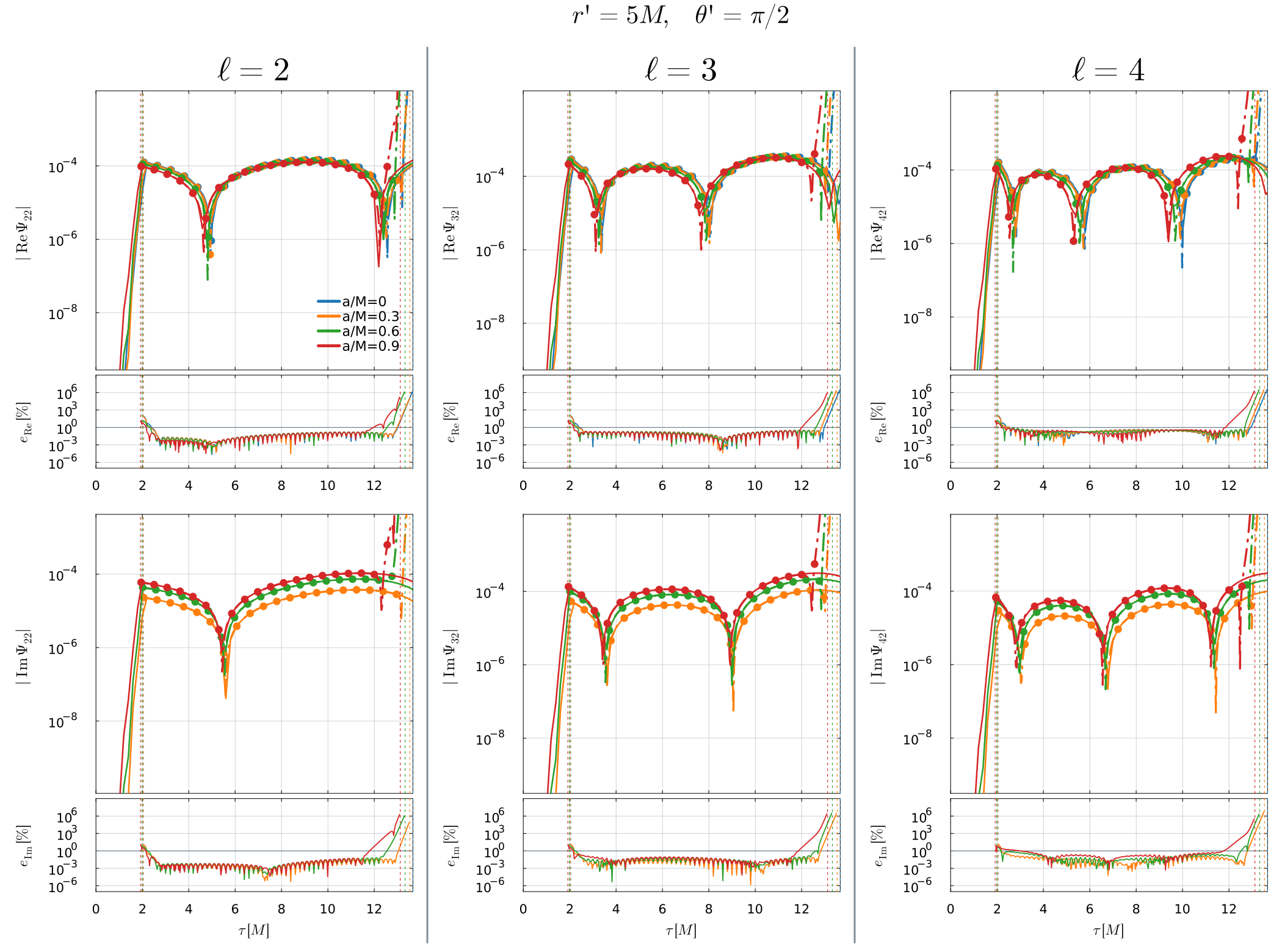}
  \caption{The same comparison as in Fig.~\ref{fig:overlay_r10_thpi2_nx300_ny40}, for $r'=5M$, $\theta'=\pi/2$, with $n_x=300$ and $n_y=40$.}
  \label{fig:overlay_r5_thpi2_nx300_ny40}
\end{figure*}

\begin{figure*}[!t]
  \includegraphics[width=\textwidth]{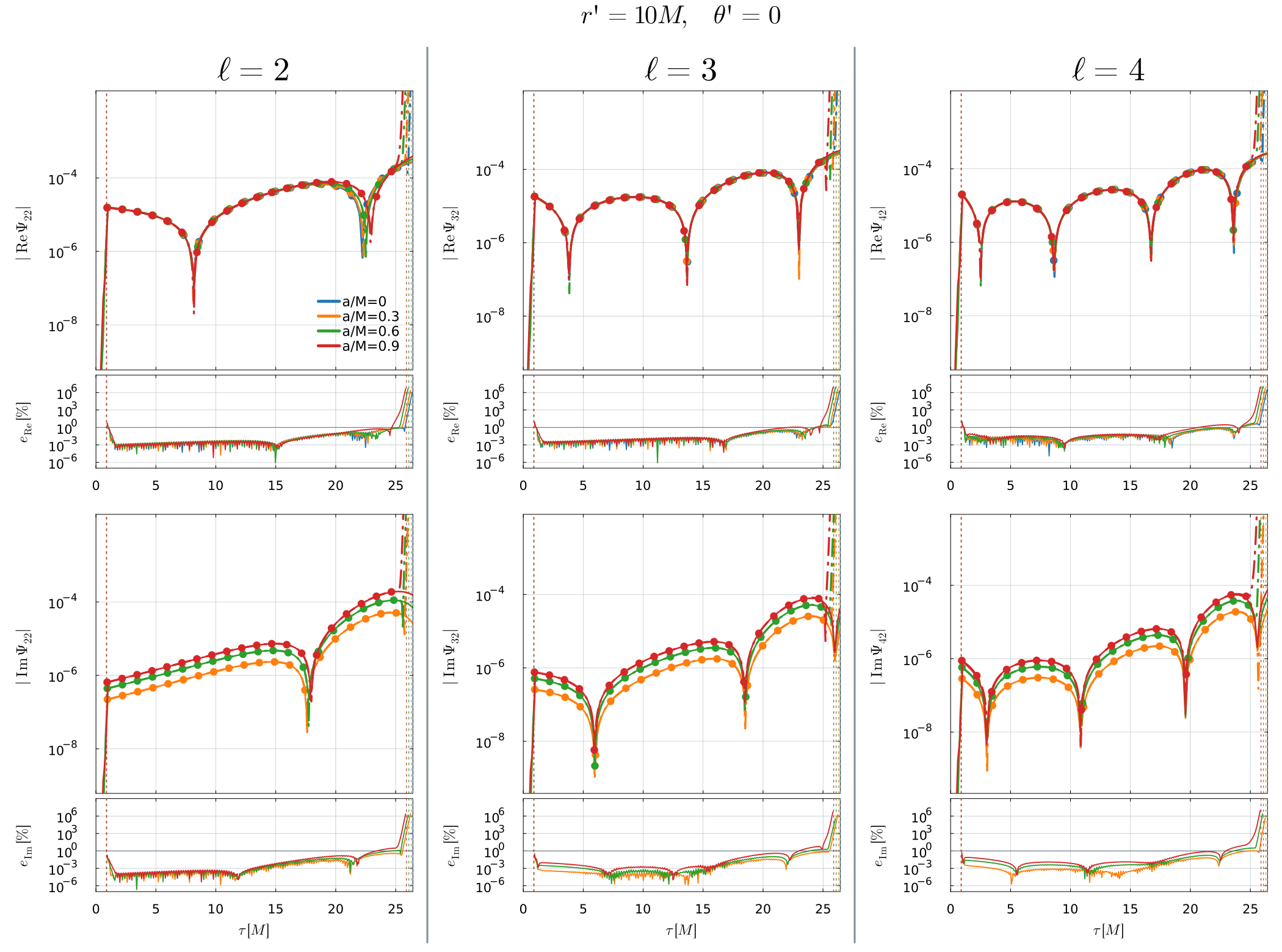}
  \caption{The same comparison as in Fig.~\ref{fig:overlay_r10_thpi2_nx300_ny40}, for $r'=10M$, $\theta'=0$, with $n_x=300$ and $n_y=40$.}
  \label{fig:overlay_r10_th0_nx300_ny40}
\end{figure*}

\begin{figure*}[!t]
  \includegraphics[width=\textwidth]{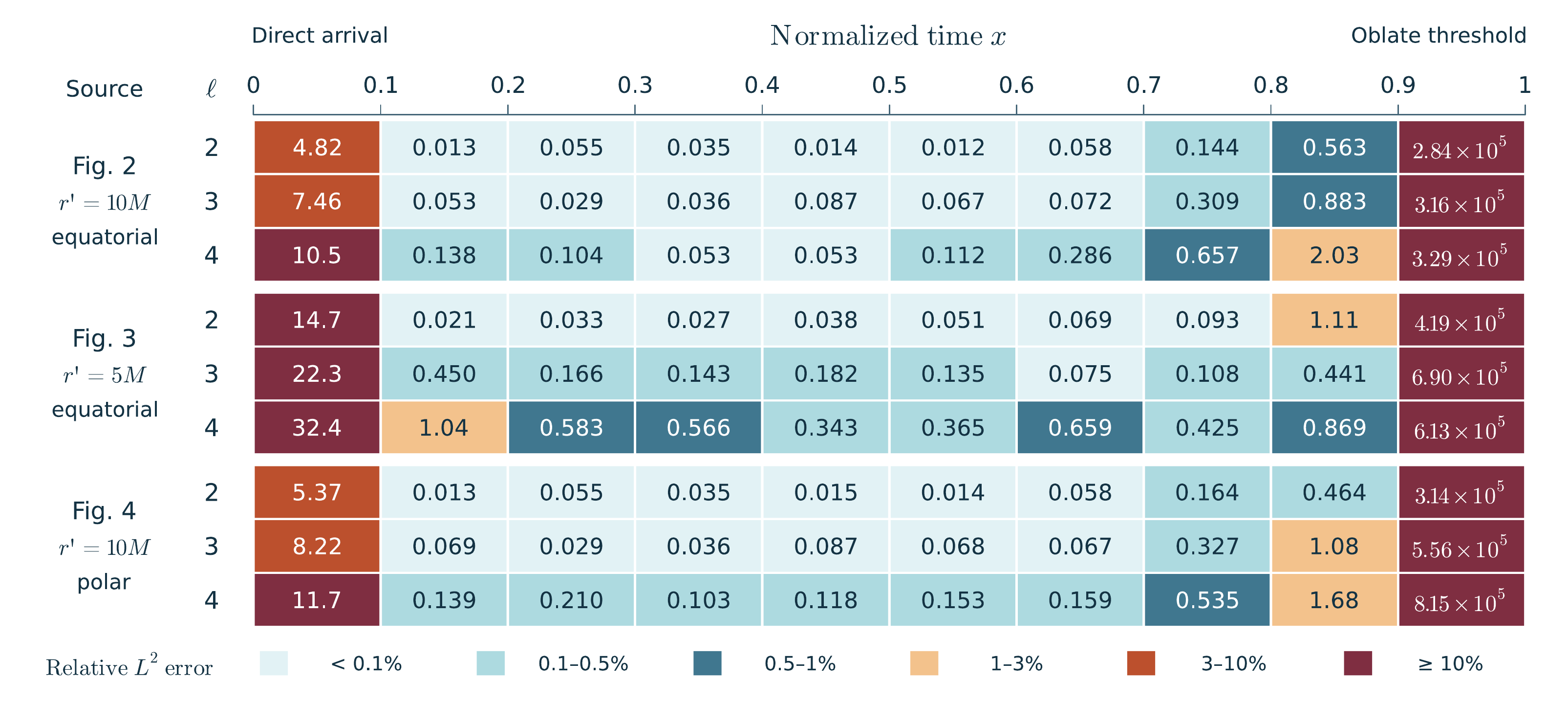}
  \caption{Relative $L^2$ errors of the complex modes in Figs.~\ref{fig:overlay_r10_thpi2_nx300_ny40}--\ref{fig:overlay_r10_th0_nx300_ny40}. Each column spans a bin of width $0.1$ in normalized time $x$. Each cell gives the largest error, in percent, among the four spins $a/M=0,0.3,0.6,0.9$. We normalize the error separately in each bin for each spin.}
  \label{fig:relative_errors}
\end{figure*}

We used Claude and Codex to help implement and test the quadrature and plotting routines. \BCrev{For Figs.~\ref{fig:overlay_r10_thpi2_nx300_ny40}--\ref{fig:relative_errors}, we use the trapezoidal rule on 1033 points equally spaced in $\log(M\sigma)$ from $M\varepsilon=0.01$ to $M\sigma_{\max}=22$. We use 256 midpoints on the right semicircle and obtain the left semicircle contribution by symmetry.}

Figure~\ref{fig:overlay_r5_thpi2_nx300_ny40} repeats the comparison in Fig.~\ref{fig:overlay_r10_thpi2_nx300_ny40} with the source moved from $r'=10M$ to $r'=5M$, keeping the source angle and numerical resolutions fixed. The displayed reference interval becomes shorter, and both the amplitudes and the positions of waveform minima change. The discrepancy grows for all three modes near the end of the interval.

Figure~\ref{fig:overlay_r10_th0_nx300_ny40} shows the comparison for a polar source ($\theta'=0$) with the same source radius ($r'=10M$) and numerical resolutions as in Fig.~\ref{fig:overlay_r10_thpi2_nx300_ny40}. Compared with Fig.~\ref{fig:overlay_r10_thpi2_nx300_ny40}, the real parts have broadly similar shapes, with a change in overall amplitude. This approximate scaling is consistent with the leading source-angle dependence carried by the spin-weighted spherical harmonics. In the Schwarzschild limit, ${}_{-2}P_{\ell 2}(0)/{}_{-2}P_{\ell 2}(1)=1/4,-1/2,1/4$ for $\ell=2,3,4$, respectively. The numerical waveforms at $a=0$ reproduce these factors: the absolute amplitudes in Fig.~\ref{fig:overlay_r10_th0_nx300_ny40} are larger by factors of $4,2,4$, respectively. At nonzero spin, the ratios depend on both time and spin, and the imaginary parts also exhibit changes in shape.

We linearly interpolate the simulated waveform to the 400 equally spaced analytic sample times. For each spin, let $x$ denote the fraction of the comparison interval elapsed since direct arrival. With $\tau'=0$, Sec.~\ref{sec:time_phase_shift} gives
\begin{equation*}
  x=\frac{\tau-I_\tau^\infty}{2(r_\ast'-\rbounce)}\,.
\end{equation*}
We split $0\leq x\leq 1$ into ten equal bins of 40 samples each. In each bin the relative $L^2$ error is the norm of the complex difference between the analytic and simulated modes divided by the norm of the simulated mode in that bin.

Figure~\ref{fig:relative_errors} shows the largest relative error among the four spins for each source, mode, and time bin. In the first bin these errors range from $4.82\%$ to \BCrev{$32.4\%$} across the nine source and mode combinations. \BCrev{In the eight interior bins, 67 of the 72 maxima fall below $1\%$. All five exceptions occur at $a/M=0.9$, four of them in the bin $0.8\leq x<0.9$. The largest interior error, $2.03\%$, occurs in this bin for $\ell=4$ in Fig.~\ref{fig:overlay_r10_thpi2_nx300_ny40}. In the last bin the maxima range from $2.84\times10^5\%$ to $8.15\times10^5\%$.}
\BCrev{For each of the 36 waveforms, the last four samples ($x>0.99$) contribute over $99\%$ of the squared residual norm in this bin. Even after excluding these samples from both norms, the relative $L^2$ error exceeds $100\%$ for 35 of the 36 waveforms.}

\BCrev{At fixed $M\sigma_{\max}=22$, we halved both quadrature step sizes twice (Sec.~\ref{sec:discussion}). In the eight interior bins, the $L^2$ difference between successive reconstructions decreased in all 288 cases, with a median reduction factor of $4.00$.}

The waveforms in Figs.~\ref{fig:overlay_r10_thpi2_nx300_ny40}--\ref{fig:overlay_r10_th0_nx300_ny40} show a weak spin dependence in their real parts, while their imaginary parts appear to scale approximately linearly with spin. This behavior is consistent with the symmetry of the Teukolsky operator \eqref{eq:teuklsky-operator},
\begin{align}
  \mathcal{T}^{\rm HPHC}_m(-a) = \mathcal{T}^{\rm HPHC}_m(a)^*\,,
\end{align}
which is inherited by the Green's function for the initial data and phase convention used here. Expanding about $\chi=0$, where $\chi=a/M$, gives
\begin{align}
  \mathrm{Re}\,\mathcal{G}_{\ell m}
  &= \mathcal{G}^{(0)}_{\ell m}
     + \chi^2 R^{(2)}_{\ell m}
     + \mathcal{O}(\chi^4)\,,\\
  \mathrm{Im}\,\mathcal{G}_{\ell m}
  &= \chi I^{(1)}_{\ell m}
     + \mathcal{O}(\chi^3)\,.
\end{align}
Here, $R^{(2)}_{\ell m}$ and $I^{(1)}_{\ell m}$ are the coefficients of the second-order spin correction to the real part and the first-order spin correction to the imaginary part, respectively. The symmetry excludes a linear term in the real part and allows one in the imaginary part.

\section{Summary and Discussion}
\label{sec:discussion}
We have formulated the prompt part of the retarded Green's function for gravitational perturbations of a Kerr black hole. We adopt a contour-closing prescription for $G^+$ and $G^-$ based on the oblate radial phases. At future null infinity, the negative-imaginary-axis contribution vanishes, and the prompt Green's function reduces to the sum of the positive-imaginary-axis branch-cut integral and the small-circle contribution associated with the branch point at $\omega=0$. We evaluated both terms using the Mano--Suzuki--Takasugi formalism, including the frequency-dependent spheroidal harmonics and their mixing into spherical modes. The reconstruction captures the earlier minima for the smaller source radius and the change in relative mode amplitudes between equatorial and polar sources. Across the three source positions and four spins, the relative $L^2$ errors in the eight interior time bins peak at \BCrev{$2.03\%$} (Fig.~\ref{fig:relative_errors}). The growth of the residuals near $x=1$ shows a loss of accuracy at the adopted resolutions. It does not establish that the PIA integral diverges.


One limitation concerns the conditions for closing the contour. We adopt the radial large-frequency phase prescription of Sec.~\ref{sec:bounce_definition}, with the oblate bounce location $\rbounce$ defined by Eq.~\eqref{eq:oblate_bounce}. This gives the boundaries $t-t'=r_\ast-r'_\ast$ and $t-t'=r_\ast+r'_\ast-2\rbounce$. In Kerr spacetime, the angular functions depend on the complex parameter $a\omega$. Their asymptotic growth or decay can depend on the source and observation angles as well as on the direction in which $\omega$ approaches infinity. These angular exponential factors may modify the application of Jordan's lemma, shift the time at which a contour changes its closing direction, or introduce an angular dependence into the boundary of the prompt region.
\BCrev{Su et al.~\cite{Su:2026gmp} have suggested that the large-arc contribution may remain non-negligible within an $O(a)$ time window around the Schwarzschild transition time. Our use of the oblate radial threshold does not resolve this uncertainty associated with the angular asymptotics.}

\BCrev{We used 259, 517, and 1033 PIA points with 64, 128, and 256 semicircle nodes, respectively. In each bin, we normalized successive $L^2$ differences by the simulated mode's $L^2$ norm. The maximum over all 36 waveforms and eight interior bins fell from $5.59\%$ to $1.40\%$, consistent with second-order convergence.}

\BCrev{Near the upper boundary, the residuals are sensitive to both the frequency cutoff and the quadrature resolution of the PIA integral. Establishing convergence in this regime requires further investigation.}

\raggedbottom
In Kerr, convergence of the spheroidal sum requires a separate check, since the truncation can split a pair of modes exchanged at an angular exceptional point. Cancellation of angular discontinuities in the full sum does not establish that the large arcs in the inverse Fourier transform vanish.

A uniform Wentzel--Kramers--Brillouin analysis of both the radial Teukolsky equation and the spin-weighted spheroidal equation at large complex frequency is needed to settle this issue. Such an analysis must track the relevant Stokes sectors and combine the radial and angular exponential factors before the frequency contour is closed. It would determine the time and angular range in which each large arc can be discarded. Comparisons at near-extremal spins, for other values of $m$, and for sources closer to the horizon would further test this prescription.

\begin{acknowledgments}
H.M.\ acknowledges support from JSPS KAKENHI Grant Nos.~JP22K03639 and JP26K21813. This research was supported in part by Perimeter Institute for Theoretical Physics. Research at Perimeter Institute is supported in part by the Government of Canada through the Department of Innovation, Science and Economic Development and by the Province of Ontario through the Ministry of Colleges and Universities.
\end{acknowledgments}

\section*{Data Availability}
We will make the waveforms and Julia scripts for Figs.~\ref{fig:overlay_r10_thpi2_nx300_ny40}--\ref{fig:relative_errors} publicly available on GitHub~\cite{BranchCutPaper}. We developed \texttt{Teukolsky.jl}~\cite{ManitaTeukolsky} for the MST calculations. Our \texttt{TeukEvolution.jl} fork~\cite{TeukEvolution} adds discrete delta initial data and mode extraction.

\pagebreak
\flushbottom
\section*{AI Use Disclosure}
We used Anthropic Claude (Sonnet~4.6, Opus~4.6--4.8, and Fable~5) and OpenAI Codex (GPT-6.3 Astra) to help write and test code, analyze results, and draft and review the manuscript. We specified the calculations and checked the results against time-domain simulations and the Schwarzschild limit.

\bibliography{ref}

\end{document}